\documentclass[floatfix,amssymb,prl,twocolumn,superscriptaddress,preprintnumbers,nofootinbib, aps]{revtex4-1}

\usepackage{amssymb,amsmath,verbatim,mathtools,needspace,enumitem,etoolbox,graphicx,physics,microtype,afterpage,bm,soul}
\usepackage[dvipsnames]{xcolor}
\definecolor{linkcolor}{rgb}{0.0,0.3,0.5}
\usepackage[unicode, colorlinks=true, linkcolor=linkcolor, citecolor=linkcolor, filecolor=linkcolor,urlcolor=linkcolor, pdfusetitle]{hyperref}
\usepackage{orcidlink}
\usepackage[all]{hypcap}
\usepackage[T1]{fontenc}
\usepackage[utf8]{inputenc}
\usepackage{tabularx}
\usepackage{booktabs}
\usepackage{float}
\usepackage{placeins}
\usepackage[export]{adjustbox}
\usepackage{subcaption}
\usepackage{lmodern}
\usepackage{ragged2e}
\allowdisplaybreaks
\usepackage{tikz}
\usepackage{color}
\usepackage{framed}
\usepackage{hyperref}
\hypersetup{colorlinks, citecolor=rossos, linkcolor=black, urlcolor=rossos}
\definecolor{rossos}{cmyk}{0,1,1,0.55}
\definecolor{bluscuro}{rgb}{0.15, 0.2, .85}
\definecolor{bluchiaro}{cmyk}{1,.3,0.,0.1}
\definecolor{ForestGreen}{rgb}{0.13, 0.55, 0.13}
\definecolor{darkblue}{rgb}{0,0, 1.39}

\newcommand{\msun}{M_{\odot}}
\newcommand{\be}{\begin{equation}}
\newcommand{\ee}{\end{equation}}
\renewcommand{\d}{{\rm d}}

\newcommand{\llp}{\left [}
\newcommand{\rrp}{\right ]}
\newcommand{\lp}{\left (}
\newcommand{\rp}{\right )}

\newcommand{\PBH}{\text{\tiny PBH}}

\usepackage{xcolor}
\definecolor{darkgreen}{RGB}{0,100,0}

\usepackage{pifont}%

\def\lsim{\mathrel{\rlap{\lower4pt\hbox{\hskip0.5pt$\sim$}}
    \raise1pt\hbox{$<$}}}         %
\def\gsim{\mathrel{\rlap{\lower4pt\hbox{\hskip0.5pt$\sim$}}
    \raise1pt\hbox{$>$}}}         %

\newcommand{\jhu}{William H.\ Miller III Department of Physics and Astronomy, Johns Hopkins University, \\ 3400 North Charles Street, Baltimore, Maryland, 21218, USA}
\newcommand{\unipd}{Dipartimento di Fisica e Astronomia ``G. Galilei'', Università degli Studi di Padova, via Marzolo 8, I-35131 Padova, Italy}
\newcommand{\infnpd}{INFN, Sezione di Padova, via Marzolo 8, I-35131 Padova, Italy}
\newcommand{\sbu}{Department of Physics and Astronomy, Stony Brook University, Stony Brook, NY 11794-3800, USA}
\newcommand{\ipht}{Institut de Physique Théorique, CEA, CNRS, Université Paris-Saclay, F-91191, Gif-sur-Yvette Cedex, France}

\begin{document}\raggedbottom

\title{Identifying extremely high-redshift black holes with LISA}

\author{Sophia Yi\orcidlink{0000-0002-9104-1734}}
\email{syi24@jh.edu}
\affiliation{\jhu}

\author{Valerio De Luca\orcidlink{0000-0002-1444-5372}}
\email{valerio.deluca@ipht.fr}
\affiliation{\ipht}

\author{Loris Del  Grosso\orcidlink{0000-0002-6722-4629}}
\email{ldelgro1@jh.edu}
\affiliation{\jhu}

\author{Gabriele Franciolini\orcidlink{0000-0002-6892-9145}}
\email{gabriele.franciolini@unipd.it}
\affiliation{\unipd}
\affiliation{\infnpd}

\author{Konstantinos Kritos\orcidlink{0000-0002-0212-3472}}
\altaffiliation{\href{mailto:konstantinos.kritos@stonybrook.edu}{konstantinos.kritos@stonybrook.edu}, NASA Hubble Fellow.}
\affiliation{\sbu}

\author{Emanuele Berti\orcidlink{0000-0003-0751-5130}}
\email{berti@jhu.edu}
\affiliation{\jhu}

\begin{abstract}
\medskip
\noindent
Astrophysical black holes are not expected to merge at redshifts $z\gtrsim 30$, yet the Laser Interferometer Space Antenna (LISA) will be sensitive to binaries well beyond this epoch. 
Using full Bayesian parameter estimation and folding in weak-lensing uncertainties, we show that LISA will be able to measure the redshift of binaries with source-frame masses of a few $\times 10^4\,M_\odot$ out to $z\sim 100$, excluding $z=30$ at more than $3\sigma$, with only a mild dependence on the prior. A single such detection would point to a primordial origin. Primordial black holes in the LISA-relevant mass range are, however, tightly constrained by abundance bounds, mostly from cosmic microwave background spectral distortions, which limit their merger rate. We identify two mechanisms that can nonetheless yield detectable  mergers. First, gas accretion can grow lighter, unconstrained primordial black holes into the LISA band while increasing the number of binaries merging at early times. Second, mild initial clustering enhances binary formation in the early Universe. Since the two scenarios populate different redshift ranges, the redshift distribution of such events would not only exclude astrophysical channels, but also reveal how a primordial population forms and grows.
\end{abstract}
\maketitle
 
\vspace{0.1cm}
\noindent{{\bf{\em Introduction.}}} 
Ground-based gravitational-wave (GW) detectors operated by the LIGO-Virgo-KAGRA (LVK) Collaboration have already observed hundreds of stellar-mass binary black holes (BBHs) merging in the local Universe~\cite{LIGOScientific:2026wfs,Authors:2026fov}. 
At the same time, the James Webb Space Telescope (JWST) has unveiled a new population of high-redshift active galactic nuclei~\cite{2026NatAs..10.1273U}, including compact, optically red sources dubbed Little Red Dots (LRDs)~\cite{Pacucci:2023oci, Matthee:2023utn,2023ApJ...959...39H,Greene:2024phl, 2023ApJ...954L...4K, Akins:2025iqo,2025ApJ...986..165T,2025arXiv251203130I}, and has pushed the frontier of the most distant supermassive BHs ever discovered~\cite{Kovacs:2024zfh}. 

\begin{figure}[t!]
    \includegraphics[width=0.99
    \linewidth]{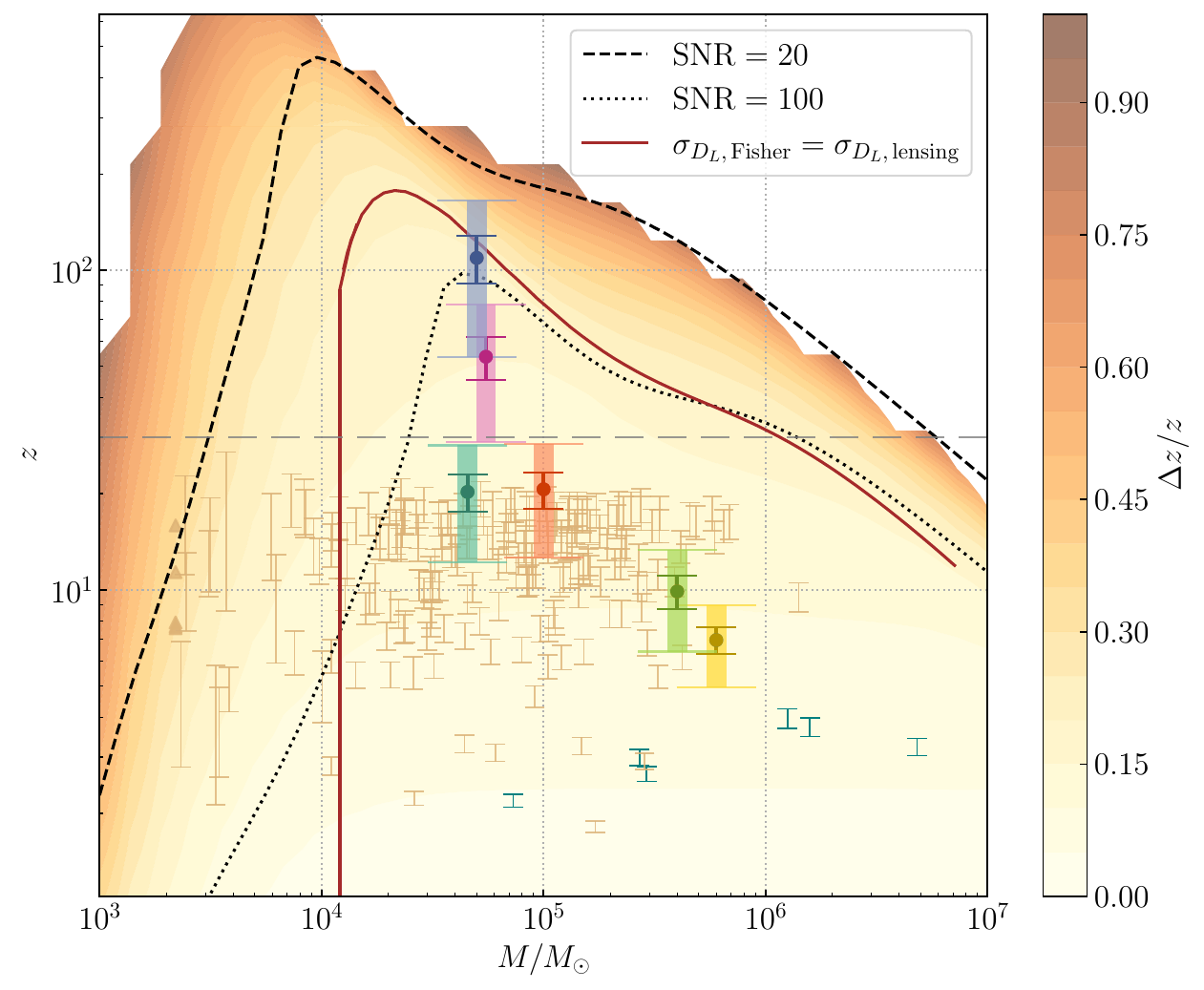}
\caption{\justifying{LISA redshift measurability as a function of the total source-frame mass $M$, accounting for both instrumental and weak-lensing errors; the two contributions are equal along the dark red line. Large error bars are the Bayesian redshift posteriors for the BBHs of Table~\ref{tbl:M_and_z} (shaded: $3\sigma$; thin bar: $1\sigma$; dot: mean). Small error bars are $1\sigma$ Fisher-matrix errors for the BACH~\cite{Barausse:2023yrx} (tan) and nuclear-star-cluster~\cite{Kritos:2024sgd} (teal) populations with mass ratio $q \leq 1.25$. The dashed gray line at $z = 30$ marks our adopted threshold between the astrophysical and primordial formation channels.}}
    \label{fig:main}
\end{figure}

In about a decade, the space-borne Laser Interferometer Space Antenna (LISA) will observe mergers of massive BH binaries in the millihertz GW band out to the cosmic dawn and beyond~~\cite{LISA:2017pwj,LISA:2024hlh,Mangiagli:2023ize}, as shown in Fig.~\ref{fig:main}.

The origin and evolution of these massive BHs is highly uncertain~\cite{Berti:2006ew,Berti:2008af,Sesana:2010wy,2010A&ARv..18..279V,Volonteri:2021sfo,LISA:2022yao}.
In the \emph{light-seed} scenario, the first astrophysical BH seeds form in dark-matter minihalos at redshifts $z \sim 20 - 30$ as remnants of the collapse of metal-free Pop~III stars~\cite{Abel:2001pr,Bromm:2001bi}, that leaves behind BHs with masses $\sim 10^{2} \, M_\odot$~\cite{Madau:2001sc,Heger:2002by,Volonteri:2002vz}. In the \emph{heavy-seed} scenario, BHs form through the direct collapse of large gas concentrations in pristine protogalaxies, typically hosted by atomic-cooling dark-matter halos in which molecular-hydrogen cooling, and hence fragmentation, is suppressed~\cite{Bromm:2002hb,Begelman:2006db,Lodato:2006hw}; this channel yields seeds with masses up to $\sim 10^{6} \, M_\odot$~\cite{Lodato:2007bs,Ferrara:2014wua}. Both seed populations subsequently grow and evolve together with their host galaxies~\cite{Volonteri:2002vz,Berti:2008af,Sesana:2010wy,Barausse:2012fy,Latif:2016qau,Klein:2015hvg,Inayoshi:2019fun,Barausse:2020mdt,Singh:2025cky,Mehta:2026jvw,2026NatAs..10.1273U,Gomez:2026pkc,2026arXiv261203906V}: binaries assemble hierarchically through halo mergers, dynamical friction, and hardening by stars and gas~\cite{Begelman:1980vb,Volonteri:2002vz}, or dynamically in dense nuclear star clusters~\cite{Kritos:2024sgd}. 
In either of these astrophysical scenarios, it is difficult to push seed formation beyond $z \sim 30$~\cite{Koushiappas:2017kqm,Barausse:2020mdt,Kritos:2024sgd,Singh:2025cky}. At $z \gtrsim 30$, the dark-matter minihalos required for Pop~III star formation, with masses $\sim 10^{5} - 10^{6}\,M_\odot$, correspond to rare high-$\sigma$ peaks of the density field, and their abundance is exponentially suppressed. Direct collapse is even more constrained, since it requires atomic-cooling halos with masses $\sim 10^{7.5} - 10^{8}\,M_\odot$~\cite{Bromm:2011cw}, which are rarer still, as well as an intense Lyman--Werner flux, which builds up only after substantial star formation (see, e.g., the blue companions of LRDs reported in Refs.~\cite{2026arXiv260527903B, Pacucci:2026occ}). As a result, direct collapse is expected to be efficient only at $z \lesssim 20$~\cite{Yue:2014sua,2014MNRAS.442.2036D}, or at $z \sim 30$ in rare regions with large streaming velocities~\cite{Tanaka:2013boa,Hirano:2017wbu}. 

The difficulty of forming seeds at $z \gtrsim 30$ motivates the consideration of a third channel: primordial black holes (PBHs)~\cite{LISACosmologyWorkingGroup:2023njw,Byrnes:2025tji}. PBHs form deep in the radiation era, for instance from the collapse of large density perturbations at horizon re-entry, with masses of the order of the horizon mass at formation time $t$, $m_\PBH \sim 10^{4}\,M_\odot\,(t/0.05\,{\rm s})$, so that the LISA-relevant mass range corresponds to formation times between neutrino decoupling and electron-positron annihilation. They can pair into binaries well before matter-radiation equality~\cite{Raidal:2024bmm}, and may constitute a fraction of the dark matter~\cite{Carr:2026hot}.

Independently of the specific population considered, it is therefore crucial to assess how well LISA will measure the redshifts of very distant binaries, as redshift is one of the key quantities for distinguishing between astrophysical and primordial channels~\cite{Chen:2019irf,DeLuca:2021wjr, Franciolini:2021tla,Ng:2022agi, Franciolini:2023opt, Mancarella:2023ehn}. 
In this Letter, we determine the maximum distance (or, equivalently, redshift) out to which LISA can not only detect massive BH binaries, but also confidently measure their redshift. With a fully Bayesian analysis, we show that, depending on the source-frame mass, LISA can measure redshifts up to $z\sim\mathcal{O}(100)$, with uncertainties that exclude $z = 30$ at more than $3\sigma$. However, a primordial interpretation of such events would not be straightforward: the formation of PBHs heavier than $\sim 10^{3}\,M_\odot$ from Gaussian inflationary perturbations is excluded by cosmic microwave background (CMB) spectral distortions~\cite{Chluba:2019nxa}, while their abundance in the LISA-relevant mass range is limited to a fraction $\lesssim 10^{-4}$ of the dark matter by dwarf-galaxy heating and by accretion-induced energy injection into the CMB~\cite{Carr:2026hot,DeLuca:2025nao}. These bounds suppress the number of events that LISA can detect above $z = 30$ well below one per year. We show that two mechanisms, namely the growth of lighter PBHs through gas accretion and initial clustering of the PBH population, may raise this number above unity. A confident high-redshift LISA observation would therefore not only exclude astrophysical channels, but also reveal how a primordial population forms and grows. 

Throughout, we assume the $\Lambda$CDM cosmology~\cite{Planck:2018vyg}. We denote component masses by a lowercase $m$, and total masses by an uppercase $M$. Additional details are provided in the Supplemental Material (SM).

\vspace{0.1cm}
\noindent{{\bf{\em Data analysis.}}} 
To investigate LISA's ability to constrain the redshift of high-redshift BBHs, we perform zero-noise parameter estimation (PE) on the systems listed in Table~\ref{tbl:M_and_z} using \texttt{lisabeta}~\cite{Marsat:2020rtl} with the \texttt{IMRPhenomXHM} waveform~\cite{Garcia-Quiros:2020qpx,Pratten:2020fqn}. In each case, we inject non-spinning, nearly face-on binaries with inclination
$\iota = 0.1\,\mathrm{rad}$ between the orbital angular momentum and the line of
sight, and mass ratio $q \equiv m_1/m_2 = 1.1$, where $m_1 \geq m_2$ are the
component masses; we avoid $q = 1$ and $\iota=0$ exactly to prevent sampling issues at the
prior boundary. 
The injected time and phase of coalescence, polarization angle,
and sky location are set to arbitrary values
common to all sources, as we expect
them to only mildly affect our constraints on the luminosity distance $D_L$; all
of these parameters are sampled in the recovery
(see Secs.~\ref{app:SNR} and~\ref{app:more_posteriors} for details and more posteriors, including the mass parameters).
We use uniform priors on all parameters except the inclination (sine prior) and the ecliptic latitude (cosine prior); the choice of prior on $D_L$ is discussed in Sec.~\ref{app:dL_prior}. Finally, we cross-check the PE errors on $D_L$ against Fisher-matrix estimates, finding good agreement (see Sec.~\ref{app:fisher}), up to a mild bias in the PE posteriors at the highest redshifts due to a partial degeneracy between $D_L$ and the sky location.

\begin{table}
\caption{\label{tbl:M_and_z}\justifying{
 Redshifts and total (source-frame) masses used in our six Bayesian PE \texttt{lisabeta} runs, as well as the $z_{99\%}$ (the 1\% percentile on the redshift) found for each source.}
}
\begin{center}
\begin{tabular}{ c|cccccc } 
 \hline
 \hline
 $z$ & 7 & 10 & 20 & 20 & 50 & 100 \\
 \hline
 $M/M_\odot$ & $6\times10^5$ & $4\times10^5$ & $10^5$ & $5\times10^4$ & $5\times10^4$ & $5\times10^4$ \\
 \hline $z_{99\%}$ & 5.4 & 7.2 & 13.9 & 14.4 & 34.4 & 64.8\\
 \hline
 \hline
\end{tabular}
\end{center}
\end{table}

At the very high redshifts we consider, the systematic uncertainty on $D_L$ due to weak lensing is expected to be comparable to or larger than the PE measurement uncertainty~\cite{Martinelli:2022elq}.
Since a convergence $\kappa$ shifts the inferred distance by $\delta D_L/D_L \simeq -\kappa$~\cite{Holz:2005df}, we model the lensing uncertainty as $\sigma_{D_L,\,{\rm lensing}}(z) = D_L\,\sigma_\kappa(z)$, with $\sigma_\kappa(z)$ given in Eq.~(C.9) of Ref.~\cite{Martinelli:2022elq} and evaluated at the injected redshift. In principle, one should inject
a lensed signal and marginalize over its magnification with a weak-lensing prior conditioned
on $D_L$. Here we consider instead unlensed injections, and approximate the marginalization by applying
an independent, zero-mean Gaussian shift with standard deviation
$\sigma_{D_L,\,{\rm lensing}}$ to each \texttt{lisabeta} posterior sample of
$D_L$ before converting to redshift. For the Fisher estimates, this amounts to adding the lensing and measurement uncertainties in quadrature. Our Gaussian prescription is conservative, as the actual magnification distribution features an extended high-magnification tail~\cite{Hirata:2010ba}, while demagnification is bounded by the empty-beam limit~\cite{Zeldovich1964,Martinelli:2022elq}. Consequently, symmetric Gaussian smearing overestimates the posterior probability of lower redshifts. The relative contributions of lensing and PE uncertainties at different redshifts are shown in Sec.~\ref{app:more_posteriors}.

\vspace{0.1cm}
\noindent{{\bf{\em Measurability results.}}} 
In Fig.~\ref{fig:main}, we summarize LISA's ability to constrain the redshift of BBHs. The binaries for which we performed PE span $z = 7 - 100$, with total masses decreasing from $6\times10^5\,M_\odot$ to $5\times10^4\,M_\odot$ as the redshift increases, since the source-frame mass that maximizes the signal-to-noise-ratio (SNR) shifts to lower values as the redshifted signal moves out of LISA's most sensitive band (cf.~Table~\ref{tbl:M_and_z}). At $z=20$, we consider two masses, $10^5\,M_\odot$ and $5\times10^4\,M_\odot$, to assess the dependence on the source mass at fixed redshift, while the three systems with $5\times10^4\,M_\odot$, at $z = 20$, $50$, and $100$, isolate the dependence on redshift at fixed mass (these are slightly offset horizontally for visibility). For each posterior, the thick shaded bars show the $3\sigma$ interval, while the central dots and the thinner solid bars show the mean and the standard deviation, respectively. 

The smallest error bars show the $1\sigma$ Fisher-matrix redshift errors for two astrophysical BBH populations, restricted to events with $q \leq 1.25$ for a fair comparison with our near-equal-mass PE. The first (tan) is the \texttt{HS-nod-SN-high-accr} model of the BACH catalog~\cite{Barausse:2023yrx}, a semi-analytic model with heavy seeds, no galaxy-BH merger delays, supernova feedback and efficient accretion, with the BH population evolved from $z = 20$ downward; this extreme scenario pushes heavy-BH mergers to the highest possible redshifts. The second (teal) describes BBHs formed in nuclear star clusters assembled through galaxy mergers in the \texttt{NewHorizon} simulation~\cite{Kritos:2024sgd}. The background contours show the relative redshift error $\Delta z/z$ obtained from a Fisher-matrix analysis of equal-mass binaries as a function of total source-frame mass and redshift, and the dashed and dotted black lines mark constant SNR values of $20$ and $100$. Here $\Delta z$ denotes the redshift error obtained by converting the total error on $D_L$ $\left(\sqrt{\sigma^2_{D_L,\text{\tiny{Fisher}}}+\sigma^2_{D_L,\text{\tiny{lensing}}}} \right)$ into an uncertainty on $z$. All redshift errors include both the PE measurement uncertainty and the weak-lensing uncertainty. 
Throughout, we neglect BH spins: aligned spins leave the leading-order inspiral
amplitude unchanged, and affect the SNR mainly by shifting the end of the inspiral
and the merger-ringdown amplitude.
They are therefore expected
to modify
$\Delta z/z$ only mildly, especially close to the SNR peak, where weak lensing is the largest contribution to the error budget. Indeed, we have verified for a few relevant cases that changing the component spins to even $\chi_{1,2}=-0.95$ and $0.95$ results in only a $\sim10\%$ change in the relative error on $D_L$, as computed from Fisher matrices. Above the dark red line in Fig.~\ref{fig:main}, the Fisher-matrix measurement error exceeds the weak-lensing error; for $M\lesssim10^4M_\odot$ the former always dominates because the in-band signal is inspiral-dominated, i.e. ${\rm SNR} \propto \mathcal{M}_z^{5/6}/D_L$, so $\sigma_{D_L}/D_L \propto (1+z)^{-5/6}\, D_L\, \mathcal{M}^{-5/6}$, with $\mathcal{M}$ the source-frame chirp mass. At $z \gtrsim 20$ the lensing error scales the same way, $\sigma_\kappa \simeq D_L/[80\,(1+z)\,\mathrm{Gpc}]$, so their ratio depends on redshift only as $(1+z)^{1/6}$, and the transition occurs at a nearly fixed source-frame mass.

For $z > 30$, the relative redshift error $\Delta z/z$ remains below $20\%$ across the source-frame mass range $10^4 \lesssim M/M_\odot \lesssim 10^6$, as long as the SNR is comfortably above $20$. For example, for a $M = 5 \times 10^4\,M_\odot$ binary injected at $z = 50$ and $z = 100$ (pink and blue bars), $z = 30$ is excluded at $\gtrsim 3\sigma$ (see dashed gray line). Following Ref.~\cite{Mancarella:2023ehn}, Table~\ref{tbl:M_and_z} also lists the redshift $z_{99\%}$ above which $99\%$ of the posterior lies, i.e., the $99\%$ credible lower bound on the source redshift: this is $z_{99\%} = 34.4$ ($64.8$) for the $z = 50$ ($100$) injection, so that both sources are confidently placed beyond the epoch of simulated astrophysical seed formation. Conversely, as the SNR approaches $20$ (dashed black line in Fig.~\ref{fig:main}), $\Delta z/z$ quickly grows above $50\%$, washing out the ability to distinguish astrophysical from primordial channels. 
An SNR of 20 therefore roughly translates to the threshold below which LISA cannot reliably locate a source due to a combination of measurement uncertainty and weak lensing error, and we adopt it as the detection criterion in the rest of this Letter.

\begin{figure*}[t]   
\centering
\includegraphics[width=.5\textwidth]{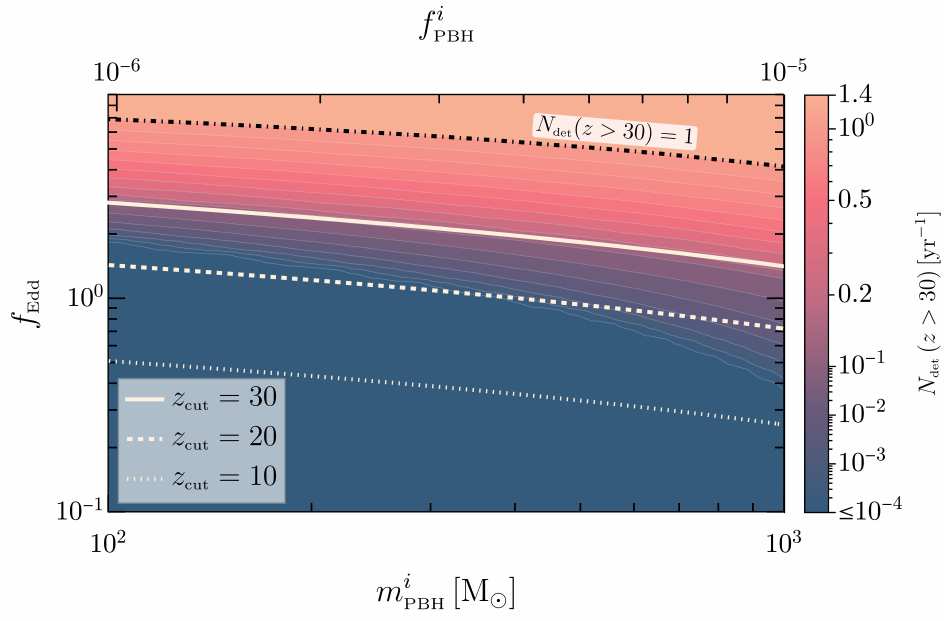}\hfill
\includegraphics[width=.5\textwidth]{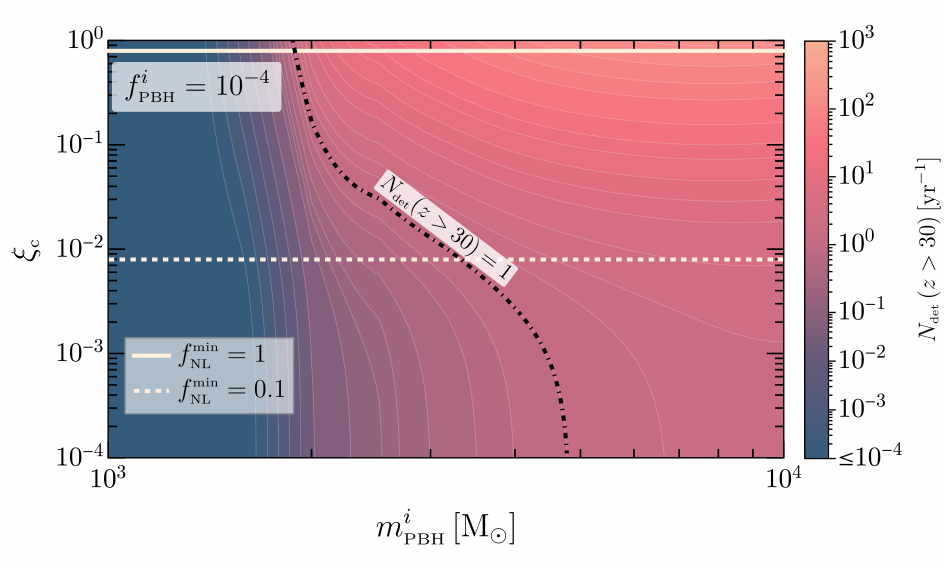}
\caption[Detection prospects for very high-redshift mergers]{\justifying
Detection prospects for very high-redshift mergers: number of detected events
at $z>30$, $N_\text{\tiny{det}}(z>30)$~[yr$^{-1}$], as a function of the initial PBH mass and of the Eddington fraction
$f_{\text{\tiny Edd}}$ (left) or the clustering amplitude $\xi_c$ (right). We
assume monochromatic PBH populations of equal-mass, non-spinning binaries, and we
count an event as detected if its SNR exceeds $20$ (see Fig.~\ref{fig:main}).}
\label{fig:rate}
\end{figure*}

\vspace{0.1cm}
\noindent{{\bf{\em Implication for PBHs.}}} 
If LISA were to confidently detect a merger at $z > 30$, astrophysical channels would be disfavored, and a primordial origin would be a more natural interpretation. It is then essential to assess whether a PBH population compatible with current bounds can produce detectable mergers at such redshifts. PBHs decouple from the Hubble flow and form highly eccentric binaries before matter-radiation equality. For PBHs originating from Gaussian density perturbations, their initial spatial distribution is Poissonian~\cite{Ali-Haimoud:2018dau,Desjacques:2018wuu}. Assuming a monochromatic mass function and equal-mass binaries, the merger-rate density reads~\cite{Sasaki:2016jop,Ali-Haimoud:2017rtz,Raidal:2017mfl,  Raidal:2018bbj,Vaskonen:2019jpv, Hutsi:2020sol,Franciolini:2022ewd}
\be
\!\!\!\mathcal{R}\simeq \frac{0.19}{\rm Gpc^{3}\,yr}
\!\lp\! \frac{f_\PBH}{10^{-4}}\!\rp^{2}\!\!
\lp \!\frac{M}{2\times10^{3}\msun}\!\rp^{-\frac{32}{37}}
\!\!\!\lp \!\frac{t}{0.1\,{\rm Gyr}}\!\rp^{-\frac{34}{37}}\!\!\!\!\!\!\!,
\label{eq:rate}
\ee
where $M = 2 m_\PBH$ is the total  mass of the PBH binary, and $f_\PBH$ is the fraction of dark matter in PBHs. This expression is valid in the small-abundance regime; it accounts for the disruption of binaries by surrounding PBHs and matter perturbations at early times and by PBH clusters at late times, respectively~\cite{Raidal:2018bbj,Hutsi:2020sol}.

To assess detectability, we compute the expected number of events $N_\text{\tiny{det}}$ per year that LISA can detect above $z = 30$ with SNR $> 20$ (see Sec.~\ref{app:SNR} of the SM for details). Even for the relatively large abundance $f_\PBH = 10^{-4}$, Eq.~\eqref{eq:rate} yields $N_\text{\tiny{det}}(z>30) \ll 1$ for $m_\PBH \lesssim 10^3\,M_\odot$. In the following, we consider two scenarios that can enhance $N_\text{\tiny{det}}(z>30)$, namely gas accretion and initial clustering, whose predictions are summarized in Fig.~\ref{fig:rate}.
For the accretion channel (left panel), we consider initial PBH masses in the window $10^2 - 10^3 \, M_\odot$ that are compatible with the $\mu$-distortion bounds~\cite{Kohri:2014lza,Nakama:2017xvq,Chluba:2019nxa,Cyr:2026pic}, while in the clustering scenario (right panel), which relies on primordial non-Gaussianity in the first place, we extend the mass range up to $10^4\,M_\odot$, keeping in mind that evading the $\mu$-distortion bounds at such masses requires strongly non-Gaussian perturbations~\cite{Unal:2020mts,Byrnes:2021jka,Juan:2022mir,Hooper:2023nnl,Byrnes:2024vjt,Pritchard:2025yda,Allegrini:2026jqt}.

In both channels, we take the maximum PBH abundance to be $f_\PBH = 10^{-4}$. This bound is set mainly by the dynamical heating of stars in dwarf galaxies~\cite{Lu:2020bmd} and by energy injection into the CMB from gas accretion onto PBHs~\cite{Ricotti:2007au,Ali-Haimoud:2016mbv,Poulin:2017bwe,Serpico:2020ehh}, for which we adopt the least constraining limit of Ref.~\cite{Agius:2024ecw}, obtained by including radiative feedback in the accretion process and neglecting the dark-matter minihalos expected around PBHs that make up a subdominant fraction of the dark matter~\cite{Mack:2006gz}, whose dynamics around such heavy PBHs and within binaries remain uncertain~\cite{Kavanagh:2018ggo}. Analyses that include minihalos without feedback find much tighter abundance bounds~\cite{Serpico:2020ehh,DeLuca:2020qqa,DeLuca:2023bcr,Agius:2024ecw}. Other probes in this mass range are comparable or weaker~\cite{Carr:2026hot}.

\emph{i) Accretion.}
A mechanism that grows the PBH mass after formation can populate the LISA-relevant mass range starting from lighter PBHs. The simplest such mechanism is gas accretion, which we parametrize as a constant fraction $f_{\text{\tiny Edd}}$ of the Eddington accretion rate, i.e., the rate at which the emitted luminosity equals the Eddington luminosity~\cite{DeLuca:2020qqa},
$\dot m =  mf_{\rm{Edd}}/\tau_{\rm Sal}$,
where $\tau_{\rm Sal} \simeq (4.5 \times 10^{8}\,{\rm yr})\, \epsilon/(1-\epsilon)$ is the Salpeter time and $\epsilon$ the radiative efficiency, so that $\tau_{\rm Sal} \simeq 50\,$Myr for $\epsilon = 0.1$. If accretion is active from an initial redshift $z_i$ down to a cutoff $z_\text{\tiny cut}$, the masses grow as
\be
g(z) \equiv \frac{m(z)}{m_i} = \exp\llp f_{\text{\tiny Edd}}\, \frac{t(z_*)-t(z_i)}{\tau_{\rm Sal}} \rrp\,, \quad z \leq z_i\,,
\label{eq:g}
\ee
where $z_* = \max(z, z_\text{\tiny cut})$, the subscript $i$ denotes quantities at the onset of accretion, and $g = 1$ for $z > z_i$. We adopt $z_i = 100$, so that accretion switches on only after the epoch at which energy injection from accreting PBHs would most strongly affect the CMB anisotropies~\cite{Serpico:2020ehh,Agius:2024ecw}. The constant-$f_{\text{\tiny Edd}}$ prescription is deliberately phenomenological: it captures the integrated accretion strength, while feedback, streaming velocities, halo formation, and duty cycles would in general make $f_{\text{\tiny Edd}}$ redshift dependent.

Slow, approximately isotropic accretion also changes the binary orbit adiabatically: as the components grow in mass, angular-momentum conservation shrinks the orbit, so that binaries merge faster. Since accretion also drives binaries toward equal masses~\cite{DeLuca:2020qqa}, we focus on equal-mass binaries, for which the merger rate after an accretion episode is enhanced as~\cite{DeLuca:2020qqa}
\be
\frac{\mathcal{R}_{\rm acc}}{\mathcal{R}} = g^{45/37}\,,
\label{eq:boost}
\ee
where $\mathcal{R}$ is Eq.~\eqref{eq:rate} evaluated at the initial masses and abundance.
Accretion thus helps twice: it increases the binary total mass, and it increases the number of binaries merging at a given time. The PBH abundance grows as well, with $f_\PBH(z) = g(z)/[(f_\PBH^{i})^{-1} - 1 + g(z)] \simeq g\, f_\PBH^{i}$ in the small-abundance limit.

In the left panel of Fig.~\ref{fig:rate}, we show $N_\text{\tiny{det}}(z>30)$ as a function of the initial PBH mass $m_\PBH^i$ and of $f_{\text{\tiny Edd}}$, for fixed $\epsilon = 0.1$. Starting from each point in this plane, we let the PBHs accrete until they reach $10^4\,M_\odot$, after which accretion is switched off; this defines $z_\text{\tiny cut}$ as the redshift at which $m_\PBH = 10^4\,M_\odot$ (white curves). The target mass lies close to the source-frame masses of a few $\times 10^4\,M_\odot$ for which LISA reaches the highest redshifts with SNR $> 20$ (see Fig.~\ref{fig:main}), while remaining within the mass range where the abundance bound $f_\PBH \lesssim 10^{-4}$ applies. We therefore fix the initial abundance such that $f_\PBH = 10^{-4}$ at $z_\text{\tiny cut}$, i.e., $f_\PBH^i \simeq 10^{-4}\,m_\PBH^i/(10^4\,M_\odot)$ (top axis), ensuring that the growing population never exceeds this bound. 
Remarkably, for initial masses $m_\PBH^i \lesssim 10^3\,M_\odot$, accessible to Gaussian perturbations, $N_\text{\tiny{det}}(z>30) \gtrsim 1$ (black dot-dashed curve) requires super-Eddington accretion~\cite{Inayoshi:2015pox}, so that the PBHs reach the target mass before $z \simeq 30$ ($z_\text{\tiny cut} \gtrsim 30$) and merge in the LISA band at sufficiently high redshift. Sub-Eddington accretion ($f_{\text{\tiny Edd}} < 1$) instead yields $N_\text{\tiny{det}}(z>30) \ll 1$ throughout this mass range. The adopted abundance is close to the minimum required for a detection: since $\mathcal{R} \propto f_\PBH^2$, lowering the final abundance to $f_\PBH = 10^{-5}$ yields no detectable events at $z > 30$ in the accretion scenario, as shown in Sec.~\ref{app:Rates} of the SM.

\emph{ii) Clustering.}
A second possibility is that PBHs are initially clustered, a scenario that naturally arises in the presence of local-type primordial non-Gaussianity, which couples long- and short-wavelength modes~\cite{Tada:2015noa,Suyama:2019cst,Ballesteros:2018swv,DeLuca:2021hcf,DeLuca:2022bjs}. This can be understood in terms of two modes. The power spectrum is enhanced at the short scale $k_s^{-1}$, corresponding to the comoving horizon scale at PBH formation, so as to give $f_\PBH \sim 10^{-4}$ for $m_\PBH \sim 10^3 - 10^4\,M_\odot$. A long mode $k_l \ll k_s$ then modulates the probability of forming PBHs, raising their number density on the larger scale $\sim k_l^{-1}$. If this scale is comparable to the mean comoving PBH separation, binaries are more likely to form in the early Universe, which raises the merger rate at fixed global abundance. To quantify this effect, we introduce the PBH correlation function $\xi(\Vec{x})$, defined through the spatial distribution of PBHs around a single PBH located at the origin. Following Ref.~\cite{Kasai:2026kpv}, we model it as
\be
    \xi(x) =  \xi_c \left(\frac{x}{x_*}\right)^{-\alpha}\,, \qquad x_* = \lp \frac{m_\PBH}{f_\PBH\, \rho_{\text{\tiny{DM}}}} \rp^{1/3}\,,
\label{eq:xi}
\ee
where $\rho_{\text{\tiny{DM}}}$ is the comoving dark-matter density, so that $x_*$ is the mean comoving PBH separation, and $\xi_c$ sets the clustering amplitude at this scale. We fix $x_* = 0.1\,{\rm cMpc}$, corresponding to $m_\PBH = 10^4\,M_\odot$ and $f_\PBH = 10^{-4}$, and $\alpha = 1.5$ (see Ref.~\cite{Kawasaki:2021zir} for a justification of this value).

We compute the merger rate with the formalism of Ref.~\cite{Kasai:2026kpv}, which accounts for the suppression due to the formation of three-body systems. In analogy with Eq.~\eqref{eq:boost}, we find that its ratio to the Poisson rate of Eq.~\eqref{eq:rate} is well described by the fit
\be
\frac{\mathcal{R}_{\rm clust}}{\mathcal{R}} \simeq e^{-\left(\frac{m_\PBH}{M_0}\right)^{p}} \lp 1 + c\,u\, e^{-a u} \rp\,,
\label{eq:clust_boost}
\ee
with $u = \xi_c \lp m_\PBH/ 10^4\,M_\odot\rp^{-q}$, $M_0 \simeq 1.7\times 10^5\,M_\odot$, $p \simeq 0.39$, $c \simeq 94$, $a \simeq 0.10$, and $q \simeq 0.53$. This expression holds for $\xi_c \lesssim 1$ and small abundances, and is approximately independent of $z$ and $f_\PBH$ in the regime of interest. The rate grows linearly with $\xi_c$ for mild clustering, before three-body suppression saturates the enhancement. Adopting instead the maximum merger rate of clustered PBHs of Refs.~\cite{Vaskonen:2019jpv, DeLuca:2021hde}, obtained by maximizing the impact of the initial clustering on binary formation and neglecting the subsequent disruption of binaries in PBH substructures, would yield slightly larger rates, and hence larger, but over-optimistic detection prospects. In the right panel of Fig.~\ref{fig:rate}, we show the resulting $N_\text{\tiny{det}}(z>30)$ as a function of the initial PBH mass and of $\xi_c$, for $f_\PBH = 10^{-4}$. 

Clustering on scales $\sim x_*$ requires enhancing the power at $k_l \sim x_*^{-1} \simeq 10 \, {\rm cMpc^{-1}}$, whose amplitude is set by the strength of the coupling between the modes $k_l$ and $k_s$, encoded in the local non-Gaussianity parameter $f_{\text{\tiny {NL}}}$. Following Ref.~\cite{DeLuca:2021hcf}, the clustering amplitude can be estimated as $\xi_c \simeq 4 \nu^4 f^2_{\text{\tiny {NL}}} A_l\, j_0(k_l x_*)$, where $A_l$ is the amplitude of the curvature power spectrum at $k_l$, $\nu \simeq \mathcal{O}(5)$ is the PBH bias factor, and $j_0$ is the zeroth-order spherical Bessel function. Since CMB $\mu-$distortion bounds restrict $A_l \lesssim 10^{-4}$ at these scales~\cite{Chluba:2019nxa}, a given $\xi_c$ maps onto a value of $f_{\text{\tiny NL}}$, with $\xi_c \simeq 0.8\, f^2_{\text{\tiny NL}}$ when the bound is saturated (horizontal lines in the top-right panel of Fig.~\ref{fig:rate}). Mild clustering, $\xi_c \simeq 10^{-1}$, thus corresponds to $f_{\text{\tiny NL}} \simeq 0.4$, a level of non-Gaussianity that is, however, nontrivial to realize in realistic inflationary models~\cite{Unal:2020mts,Byrnes:2021jka,Juan:2022mir,Hooper:2023nnl,Byrnes:2024vjt,Pritchard:2025yda,Allegrini:2026jqt}. For such values of $\xi_c$, the number of detected events grows well above unity as the initial PBH mass increases, reaching $\simeq 20$ for $m_\PBH^i \simeq 10^4\,M_\odot$. Clustering is therefore more robust to changes of the assumed abundance: for $f_\PBH = 10^{-5}$, it still yields a few detectable events at $z > 30$ (see Sec.~\ref{app:Rates}). The black dot-dashed curve marks $N_\text{\tiny{det}}(z>30) = 1$: in the limit $\xi_c \to 0$, one recovers the Poisson result in Eq.~\eqref{eq:rate}, which reaches order unity only for $m_\PBH^i \simeq 10^4\,M_\odot$, while increasing $\xi_c$ lowers the mass required for a detection, down to a few $\times 10^3\,M_\odot$ for $\xi_c \sim 1$.

We assume that the accretion bounds $f_\PBH \lesssim 10^{-4}$ also hold for clustered PBHs. This is justified if each PBH accretes independently, i.e.\ if its Bondi radius is much smaller than the typical separation within clusters, set by the clustering scale $x_*$,  which is the case for the parameters considered here~\cite{Hutsi:2019hlw}.

\vspace{0.1cm}
\noindent{{\bf{\em Conclusions.}}}
Using full Bayesian PE including weak lensing, we have shown that LISA can detect massive BH mergers at redshifts beyond the reach of astrophysical channels ($z \gtrsim 30$), and confidently place them there. For near-equal-mass binaries of a few $\times 10^4\,M_\odot$, the redshift is measured out to $z\sim\mathcal{O}(100)$, and $z\simeq 30$
is excluded at more than $3\sigma$. As astrophysical catalogs predict no detectable mergers above $z\simeq 30$, such a detection would point to a primordial origin.

PBHs heavier than $\sim 10^3\,M_\odot$ from Gaussian perturbations would violate CMB spectral-distortion bounds, but detectable mergers at such masses can still arise in two ways. Super-Eddington accretion can grow lighter PBHs into the LISA band and speed up their mergers, giving about one detection per year at $z>30$ and constraining their growth rate. Primordial non-Gaussianity evades the spectral-distortion bounds and enhances early binary formation, giving $\mathcal{O}(10)$ detections per year at $z>30$ for $\sim 10^4\,M_\odot$ PBHs. Accreting PBHs are detectable up to $z\simeq 50$ and clustered ones up to $z\simeq 100$, so the redshift distribution would reveal how the population forms and grows.

Our conclusions rest on deliberately simple ingredients: nearly face-on, non-spinning, equal-mass binaries; monochromatic populations; a constant Eddington ratio; and the least constraining CMB bound on the PBH abundance. Natural extensions include spinning binaries, extended PBH mass functions, more realistic accretion histories, and a hierarchical Bayesian population analysis in which the astrophysical and primordial hypotheses are tested against each other, each with a redshift prior given by its own predicted merger rate. We leave these extensions to future work.

\vspace{0.1cm}
\noindent{{\bf{\em Acknowledgments.}}}
We thank Francesco Iacovelli for helpful discussions regarding the PE results. E.B., V.D.L., L.D.G., K.K. and S.Y. are supported by NSF Grants No.~AST-2606672, No.~PHY-2513337, No.~PHY-090003, and No.~PHY-20043, by the Simons Foundation [MPS-SIP-00001698, E.B.], and by the Simons Foundation International [SFI-MPS-BH-00012593-02]. This project has received funding from the European Union’s Horizon Europe research and innovation programme under the Marie Skłodowska-Curie Staﬀ Exchanges grant agreement No.~101299389 (STRONG). 
G.F. acknowledges support from the Italian Ministero dell'Università e della Ricerca through the FIS 3 project FIS-2024-02546 “PRIMAVERA” (CUP C53C25001070001), the Departments of Excellence grant 2023–2027 “Quantum Frontier”, as well as from Istituto Nazionale di Fisica Nucleare (INFN) through the Theoretical Astroparticle Physics (TAsP) project.
G.F. acknowledges the hospitality and support of the Mainz
Institute for Theoretical Physics (MITP) during the
scientific program ``The Phenomenology of Primordial Black
Holes'' in July 2026.
K.K.~acknowledges support by NASA through the NASA Hubble Fellowship Grant No. HST-HF2-51608.001-A awarded
by the Space Telescope Science Institute, which is operated by the Association of Universities for Research
in Astronomy, Inc., for NASA, under contract NAS5-26555.  S.Y. is supported by
the NSF Graduate Research Fellowship Program under
Grant No. DGE2139757, and by a William H. Miller III
Graduate Fellowship.
Part of this work was carried out at the Advanced Research Computing at Hopkins (ARCH) core facility (\url{https://www.arch.jhu.edu/}), which is supported by the NSF Grant No. OAC-1920103.

\bibliography{refs}

\clearpage 

\onecolumngrid
\begin{center}
    {\bf Supplemental Material}
\end{center}

\setcounter{section}{0}
\setcounter{secnumdepth}{3}
\setcounter{equation}{0}
\setcounter{figure}{0}
\setcounter{table}{0}
\renewcommand{\thesection}{S\arabic{section}}
\renewcommand{\theequation}{S\arabic{equation}}
\renewcommand{\thefigure}{S\arabic{figure}}
\renewcommand{\thetable}{S\arabic{table}}
\renewcommand{\theHsection}{S\arabic{section}}
\renewcommand{\theHequation}{S\arabic{equation}}
\renewcommand{\theHfigure}{S\arabic{figure}}
\renewcommand{\theHtable}{S\arabic{table}}

\section{Signal-to-noise ratio and detection probability}
\label{app:SNR}
\noindent
To estimate the number of detectable events, we adopt a simplified model of the LISA response, based on the long-wavelength and static-detector approximations described below. For the PE and Fisher-matrix analyses, we instead use the full LISA response, including both its time and frequency dependence, as modeled in Ref.~\cite{Marsat:2020rtl}.

The SNR of a binary with intrinsic parameters $\boldsymbol{\theta}$ (here, the component masses, with spins set to zero) at redshift $z$ depends on its orientation relative to the detector only through a projection factor $w\in[0,1]$, $\rho = w\,\rho_{\rm opt}(\boldsymbol{\theta},z)$, 
where $\rho_{\rm opt}$ is the SNR of an optimally oriented source, i.e., located directly overhead and seen face-on.

To compute $w$, we model LISA in the long-wavelength limit as two independent, co-located interferometers, the channels I and II of Ref.~\cite{Cutler:1997ta}. For a source at sky position $(\vartheta,\varphi)$ in the detector frame and with polarization angle $\psi$, the antenna pattern functions of channel I are
\begin{align}
  F_+^{\rm I} &= \tfrac{1}{2}\left(1+\cos^2\vartheta\right)\cos 2\varphi\,\cos 2\psi
                - \cos\vartheta\,\sin 2\varphi\,\sin 2\psi\,,\\
  F_\times^{\rm I} &= \tfrac{1}{2}\left(1+\cos^2\vartheta\right)\cos 2\varphi\,\sin 2\psi
                + \cos\vartheta\,\sin 2\varphi\,\cos 2\psi\,,
\end{align}
while channel II has the same pattern rotated by $45^\circ$, $F_{+,\times}^{\rm II}(\vartheta,\varphi,\psi)=F_{+,\times}^{\rm I}(\vartheta,\varphi-\pi/4,\psi)$. The overall factor $\sqrt{3}/2$, arising from the $60^\circ$ angle between the arms, is absorbed into $\rho_{\rm opt}$. Since the SNRs of the two channels add in quadrature, the projection factor for a binary with inclination $\iota$ is
\begin{equation}
  w^2 = \frac{1}{2}\sum_{A={\rm I,II}}
  \left[\frac{\left(1+\cos^2\iota\right)^2}{4}\left(F_+^{A}\right)^2
        + \cos^2\iota\left(F_\times^{A}\right)^2\right],
  \label{eq:w_LISA}
\end{equation}
normalized so that $w=1$ for an overhead, face-on binary.

We assume isotropic sky positions and orientations: $\cos\vartheta$ and $\cos\iota$ are uniform in $[-1,1]$, while $\varphi$ and $\psi$ are uniform in $[0,2\pi)$. A source is detected when $\rho>\rho_{\rm thr}$, so that its detection probability is the fraction of orientations for which the projected SNR exceeds the threshold, i.e., the survival function of $w$,
\begin{equation}
  p_\text{\tiny det}(\boldsymbol{\theta},z)
  = P\!\left(w>\frac{\rho_{\rm thr}}{\rho_{\rm opt}(\boldsymbol{\theta},z)}\right),
  \label{eq:pdet}
\end{equation}
which we tabulate by Monte Carlo sampling of Eq.~\eqref{eq:w_LISA} with $10^7$ random orientations, and evaluate for $\rho_{\rm thr}=20$. By construction, $p_{\rm det}\to1$ for $\rho_{\rm opt}\gg\rho_{\rm thr}$, while $p_{\rm det}=0$ for $\rho_{\rm opt}<\rho_{\rm thr}$, since no orientation can then lift the SNR above threshold. This detection probability enters the number of detectable events, Eq.~\eqref{eq:Ndet_main}, which we integrate up to $z_{\rm max} = 300$.

The number of detections is computed using 
\be
N_\text{\tiny{det}}(z>30) \simeq \int_{30}^{300} \d z\, \frac{\mathcal{R}(z)}{1+z}\, \frac{\d V_c}{\d z}\, p_\text{\tiny det} (z)\,,
\label{eq:Ndet_main}
\ee
where $\d V_c/\d z$ is the comoving volume element, the factor $1/(1+z)$ accounts for cosmological time dilation, and $p_\text{\tiny{det}}$ is the fraction of sky positions and orientations for which the SNR exceeds the threshold.

\begin{figure}[t!]
    \centering
    \includegraphics[width=0.5
    \linewidth]{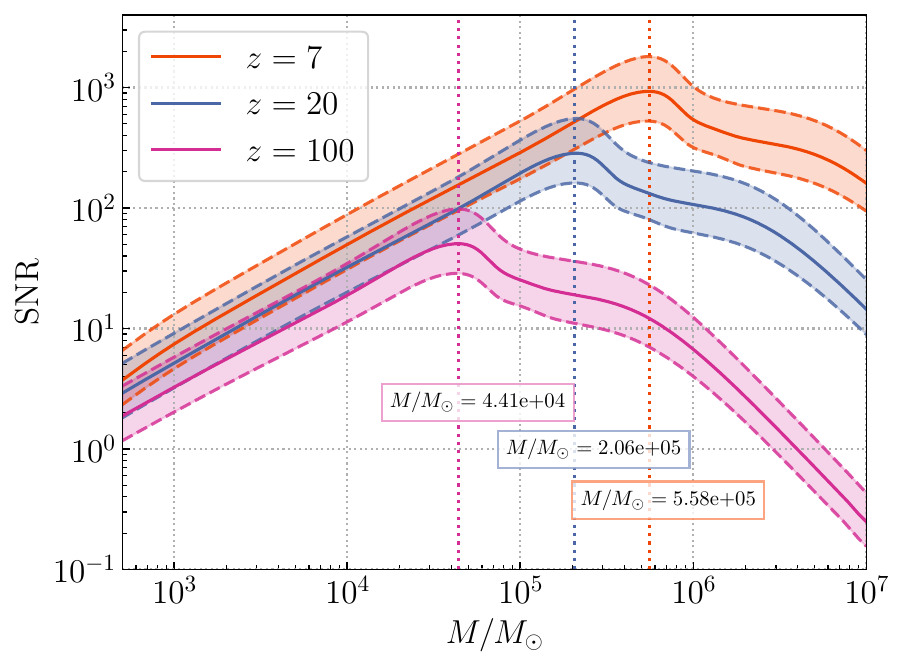}
    \caption{\justifying{SNR as a function of source-frame total mass for equal-mass binaries at different redshifts. The upper (lower) dashed lines on each band show the SNR for face-on (edge-on) binaries, with the solid line in the middle showing results for $\iota=\pi/3$. For PE, we choose total masses close to the values that maximize the SNR for the given redshift (as marked by the vertical dotted lines). }}
    \label{fig:snr_vs_M}
\end{figure}

Figure~\ref{fig:snr_vs_M} shows the SNR as a function of the total source-frame mass for equal-mass binaries at $z = 7$, $20$, and $100$. Each band spans the range between face-on (upper dashed curve) and edge-on (lower dashed curve) binaries, illustrating how strongly the orientation affects the SNR at fixed mass and redshift, while the solid curve corresponds to an intermediate inclination $\iota = \pi/3$. At each redshift, the SNR peaks at a source-frame mass for which the redshifted signal falls in LISA's most sensitive band; this mass decreases with increasing redshift, from $\simeq 5.6\times10^5\,M_\odot$ at $z = 7$ to $\simeq 4.4\times10^4\,M_\odot$ at $z = 100$ (vertical dotted lines). We choose the masses of our PE runs close to these values (see Table~\ref{tbl:M_and_z}).

In Eq.~\eqref{eq:w_LISA} we treat LISA as a static detector. In reality, the constellation orbits the Sun and rotates in its own plane, both with a one-year period, so that the antenna pattern functions change over the observation. Neglecting this motion is a good approximation as long as the signal stays in band for at most a few months before coalescence, so that the detector response is effectively constant while the SNR accumulates~\cite{Berti:2004bd,Berti:2005qd}. Since the time to coalescence from a given frequency $f$, $\tau_\text{\tiny GW}\simeq\frac{5}{256}\,(\pi f)^{-8/3}\left(G\mathcal{M}_z/c^3\right)^{-5/3}$ with $\mathcal{M}_z=(1+z)\mathcal{M}$ the redshifted chirp mass, decreases with $\mathcal{M}_z$, this condition is satisfied for the large source masses ($\gtrsim 10^3 \, M_\odot$) and high redshifts considered in this work.

\section{Further results and posteriors}
\label{app:more_posteriors}
\noindent 
For the PE runs, we sampled in the eleven parameters listed in Table~\ref{tbl:pe_params}.
\begin{table}
\caption{\label{tbl:pe_params}\justifying{
 Parameters used in PE with their descriptions (center column) and injected values (right column). In each run, we varied the injected total mass and distance (converted from the redshifts given in Table~\ref{tbl:M_and_z}).  }
}
\begin{center}
\begin{tabular}{ ccc } 
 \hline
 \hline
 Name & Description & Value \\
  \hline
 $\mathcal{M}_c$ & Chirp mass & Computed from the total masses in Table~\ref{tbl:M_and_z} and $q=1.1$ \\
 $q$ & Mass ratio ($m_1/m_2>1$) &  1.1  \\
 $\chi_+$ & $(m_1\chi_1 + m_2\chi_2)/M$ & 0  \\
 $\chi_-$ & $(m_1\chi_1 - m_2\chi_2)/M$ & 0  \\
 $D_L$ & Luminosity distance & See Table~\ref{tbl:M_and_z} \\
 $\delta t$ &  Difference between coalescence time and reference epoch (years) & 0.0 \\
 $\iota$ & Inclination angle & 0.1 \\
 $\phi$ & Azimuthal phase of observer & 0.2\\
 $\lambda_L$ & Ecliptic longitude in LISA frame  & 1.8 \\
 $\beta_L$ & Ecliptic latitude in LISA frame & 0.9 \\
 $\Psi_L$ & Polarization angle in LISA frame & 1.7\\
 \hline
 \hline
\end{tabular}
\end{center}
\end{table}

\begin{figure}[t!]
\centering
\includegraphics[width=0.32\textwidth, valign=c]{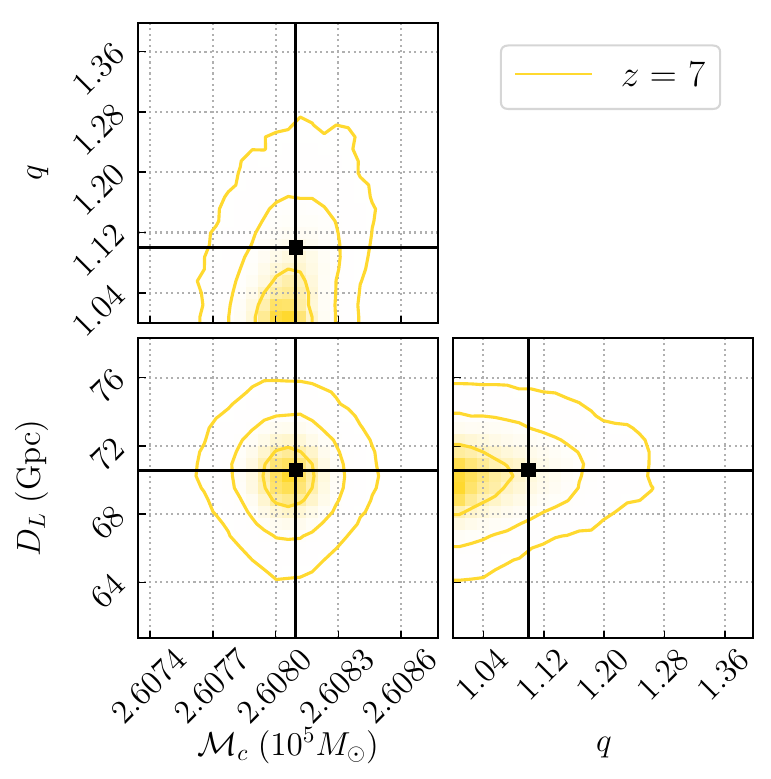}
\includegraphics[width=0.32\textwidth, valign=c]{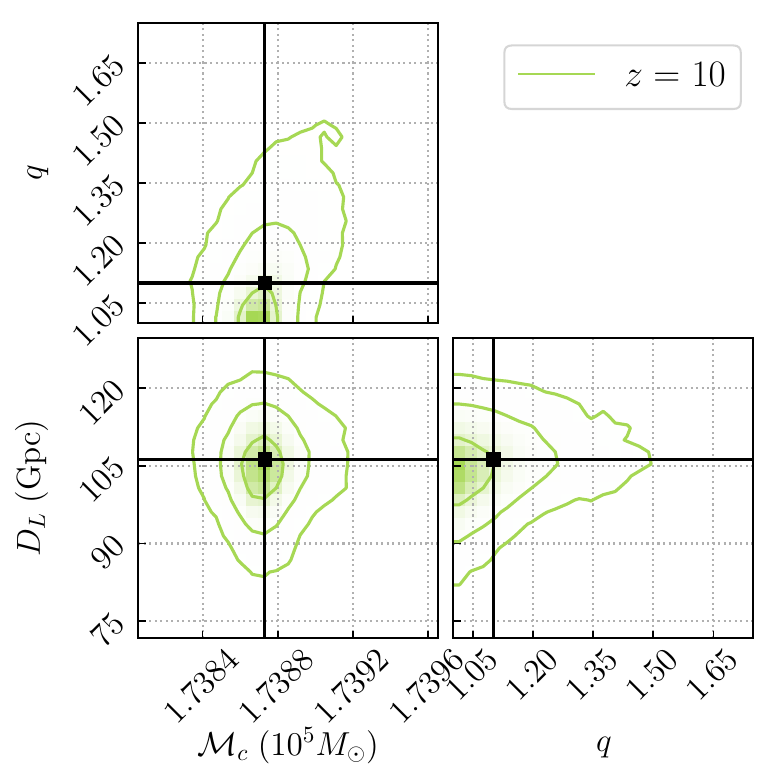}
\includegraphics[width=0.32\textwidth, valign=c]{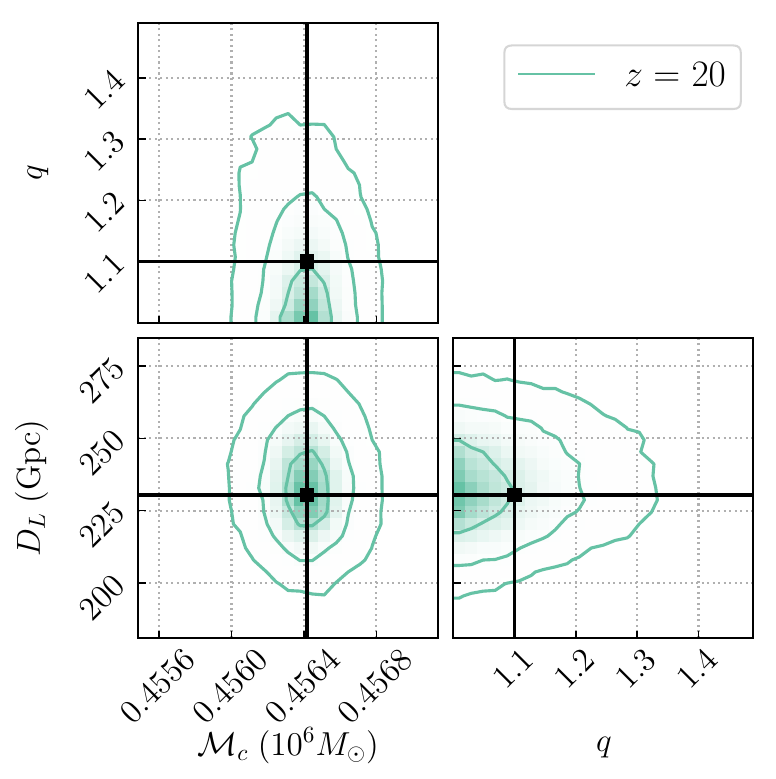}
\includegraphics[width=0.32\textwidth, valign=c]{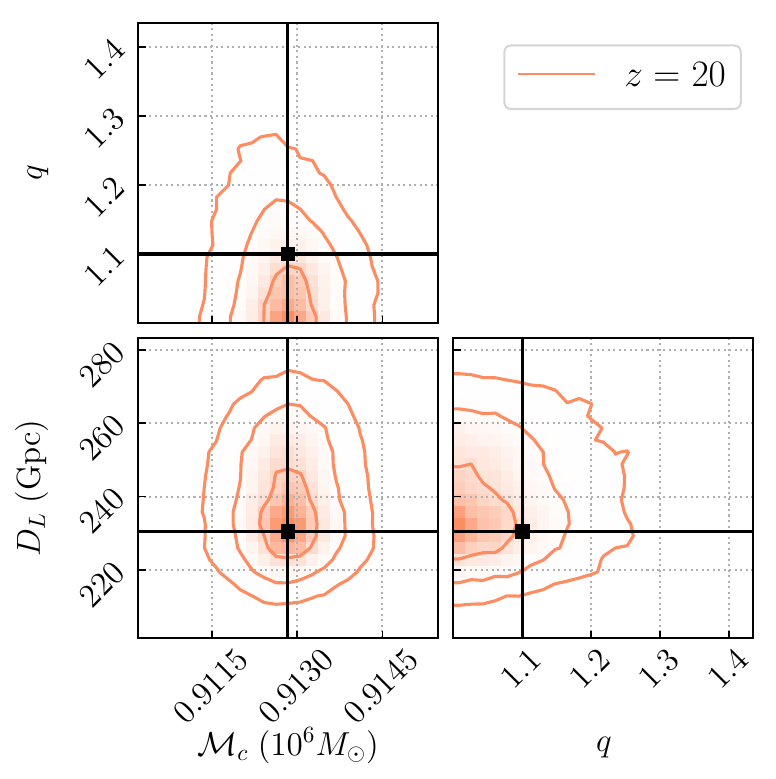}
\includegraphics[width=0.32\textwidth, valign=c]{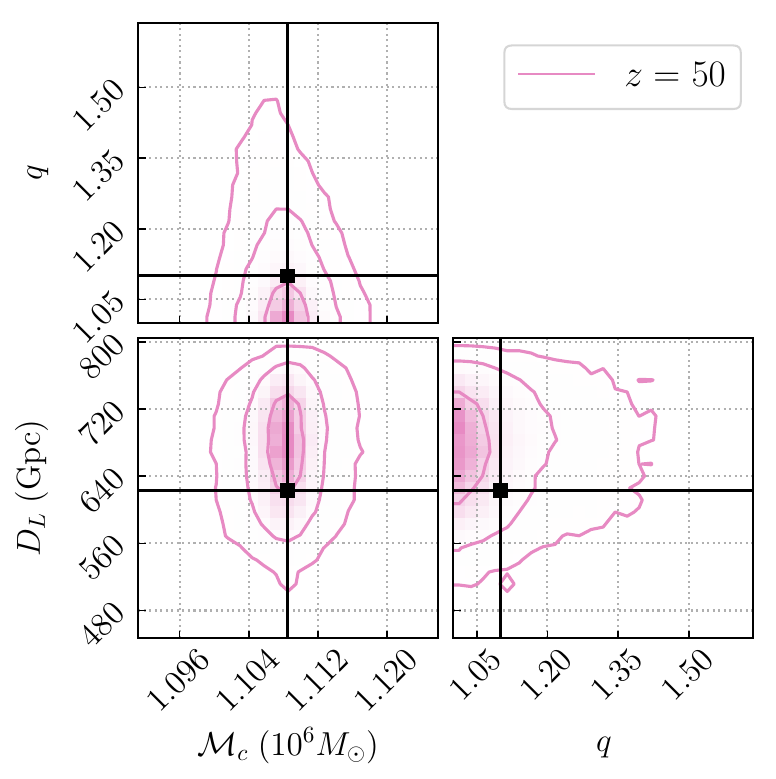}
\includegraphics[width=0.32\textwidth, valign=c]{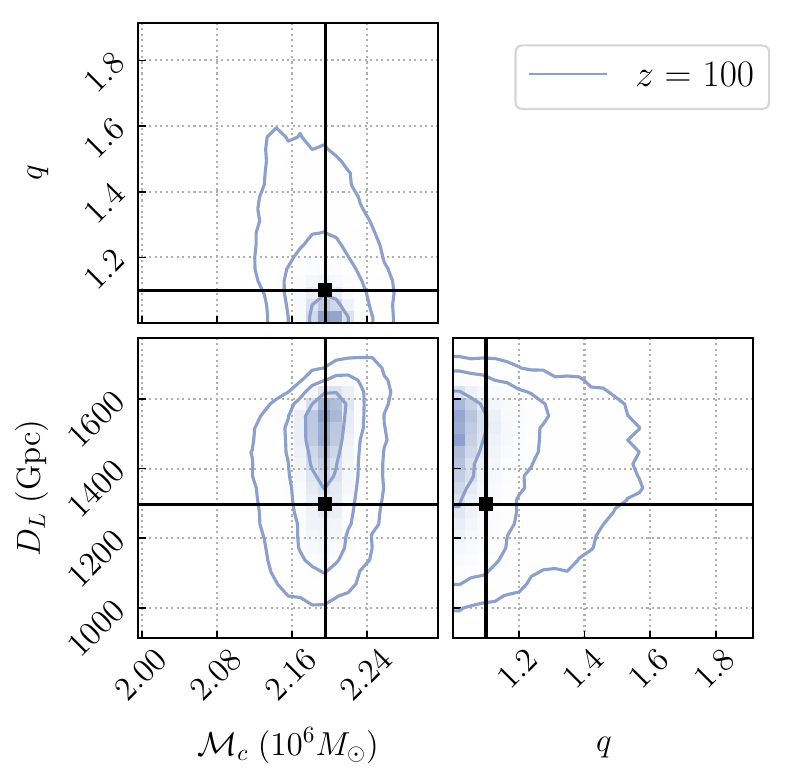}
\caption{Corner plots of the mass parameters and distance for all PE runs considered in the main text.}
\label{fig:corner}
\end{figure}

In the main text, we focused on LISA's ability to constrain the origin of very high-redshift BBHs through measurements of their distance. Additional information on their origin is carried by their masses. In Fig.~\ref{fig:corner}, we show for completeness that LISA also measures the detector-frame mass parameters (here, chirp mass and mass ratio) of the BBHs listed in Table~\ref{tbl:M_and_z} with excellent accuracy. These are determined by the phase evolution of the signal and are therefore unaffected by weak lensing, which only rescales its amplitude; accordingly, the error on $D_L$ shown in Fig.~\ref{fig:corner} is the PE measurement error alone. Source-frame masses, $m = m_z/(1+z)$, instead inherit the full redshift uncertainty, lensing included, so that their relative error is $\simeq \Delta z/(1+z)$.

\begin{figure}[t!]
\centering
\includegraphics[width=0.176\textwidth, valign=c]{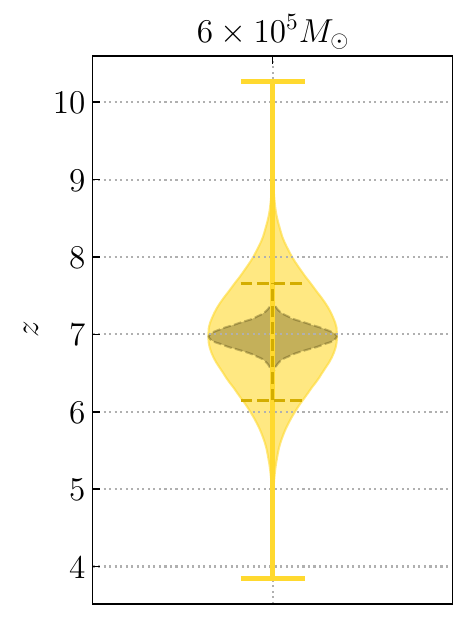}
\includegraphics[width=0.176\textwidth, valign=c]{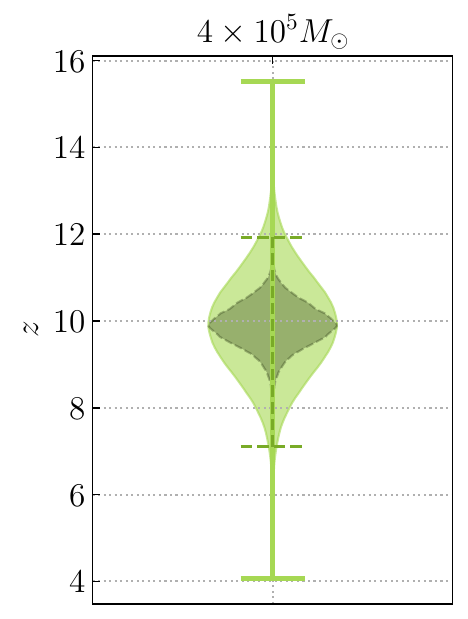}
\includegraphics[width=0.267\textwidth, valign=c]{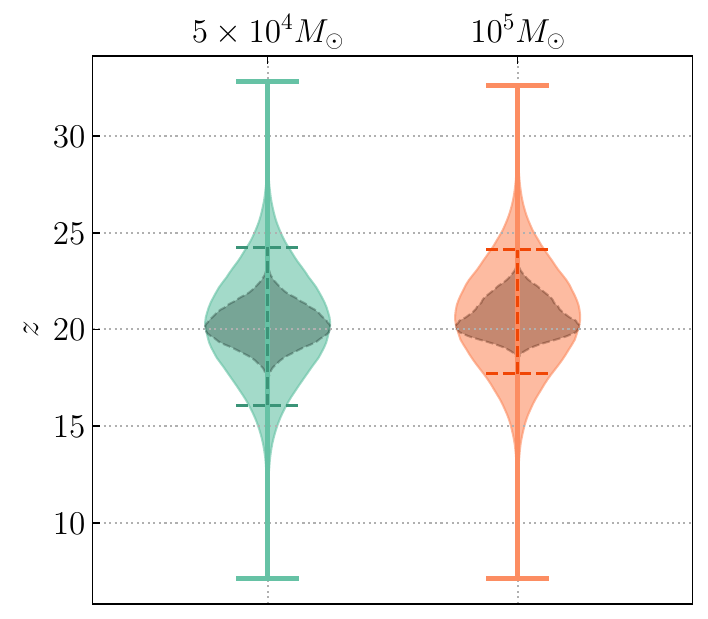}
\includegraphics[width=0.176\textwidth, valign=c]{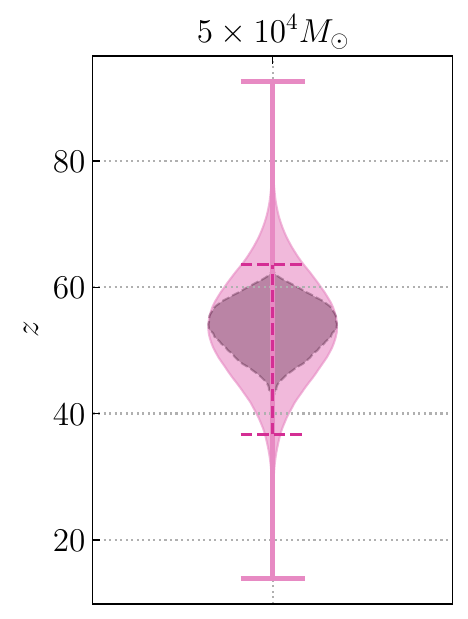}
\includegraphics[width=0.18\textwidth, valign=c]{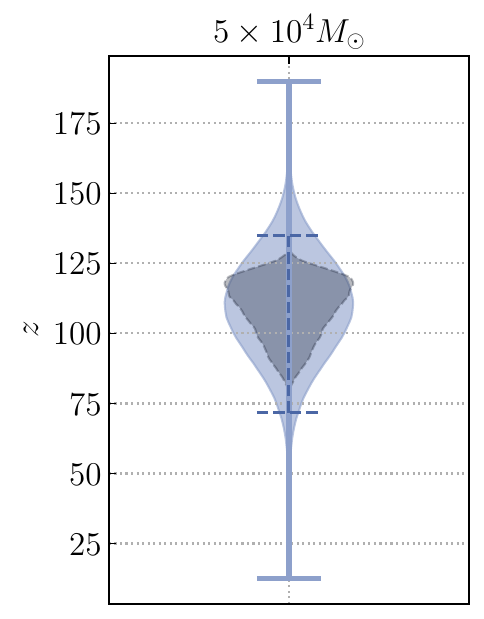}
\caption{\justifying{Redshift posteriors for the BBHs listed in Table~\ref{tbl:M_and_z}, labeled by their total source-frame mass. The large violin plots show the total error on $z$, including both the PE measurement uncertainty and weak lensing, as in Fig.~\ref{fig:main}. The smaller, darker violin plots with dashed outlines show the PE measurement uncertainty alone. The comparison shows that the total error is dominated by weak lensing. }}
\label{fig:PE}
\end{figure}

In Fig.~\ref{fig:PE}, we show the full redshift posteriors for the BBHs listed in Table~\ref{tbl:M_and_z}. The large violin plots show the total error on $z$, including both the PE measurement uncertainty and weak lensing, as represented in Fig.~\ref{fig:main}. The smaller, darker violin plots show instead the distribution obtained by converting the PE samples on $D_L$ directly into redshift samples, without lensing. The comparison shows that the total error is dominated by weak lensing, as expected for systems chosen close to the SNR peak (see the discussion of Fig.~\ref{fig:main} in the main text).

\section{Choice of prior on $D_L$}
\label{app:dL_prior}
\noindent
For nearly all of the PE runs, we implemented very broad uniform priors on $D_L$ ranging from 600 Mpc to $10^6$ Mpc. For the run with $z=100$, which corresponds to a luminosity distance greater than $10^6$ Mpc, we instead use a uniform prior from $10^5-2\times10^7$ Mpc. This covers a range of $D_L$ from less than 0.1 to more than 15 times the injected value. 

For such high-redshift sources, other studies (see e.g.~\cite{Ng:2021sqn,Mancarella:2023ehn})
have instead assumed a prior uniform in comoving volume and source-frame time, rather than
uniform in $D_L$ (and in the detector-frame time). The uniform-in-comoving-volume prior is more conservative, as it gives less support to high redshifts
and shifts the weight towards lower ones. Neither choice is uniquely justified on physical
grounds. Ideally, one should compare the astrophysical and primordial hypotheses directly, each with a redshift prior given by its own predicted merger rate.
However, we find that the choice of prior does not seem to have a large impact on the posterior anyway; the likelihood is quite informative even for the $z=100$ case. We confirm this in two ways: first, upon applying rejection sampling to the posteriors to effectively ``undo'' the prior, we find that the shape of the remaining distribution is the same as that of the original posterior, suggesting that the prior has minimal influence. Second, we repeat PE with larger and smaller prior ranges; in each case, the entirety of the distribution is well-contained within the bounds, with the furthest extents of the posterior far from both edges of the prior. This further confirms that the prior choice has no significant effect on the measurement uncertainty we find. This is in stark contrast with third-generation ground-based detectors, for which sources at $z \gtrsim 30$ are observed with SNRs of only $\mathcal{O}(10)$, so that the redshift posteriors are broad and the choice of prior can significantly shift them toward lower redshifts~\cite{Ng:2021sqn,Mancarella:2023ehn}. For suitable source masses, LISA instead achieves SNRs of order $100$ even at $z \sim \mathcal{O}(100)$ (see Fig.~\ref{fig:main}), so that the posterior is dominated by the likelihood.

\begin{figure}[t!]
\centering
\includegraphics[width=0.98\textwidth]{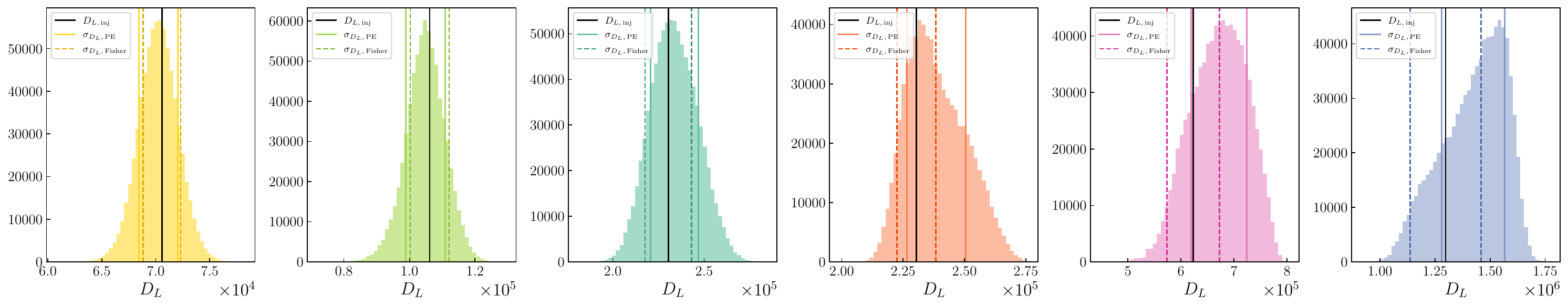}
\caption{\justifying{Standard deviations estimated from a Fisher analysis compared against the true standard deviations of the posterior samples from PE.}}
\label{fig:fish_vs_PE}
\end{figure}

\begin{figure}[t!]
\centering
\includegraphics[width=0.38\textwidth]{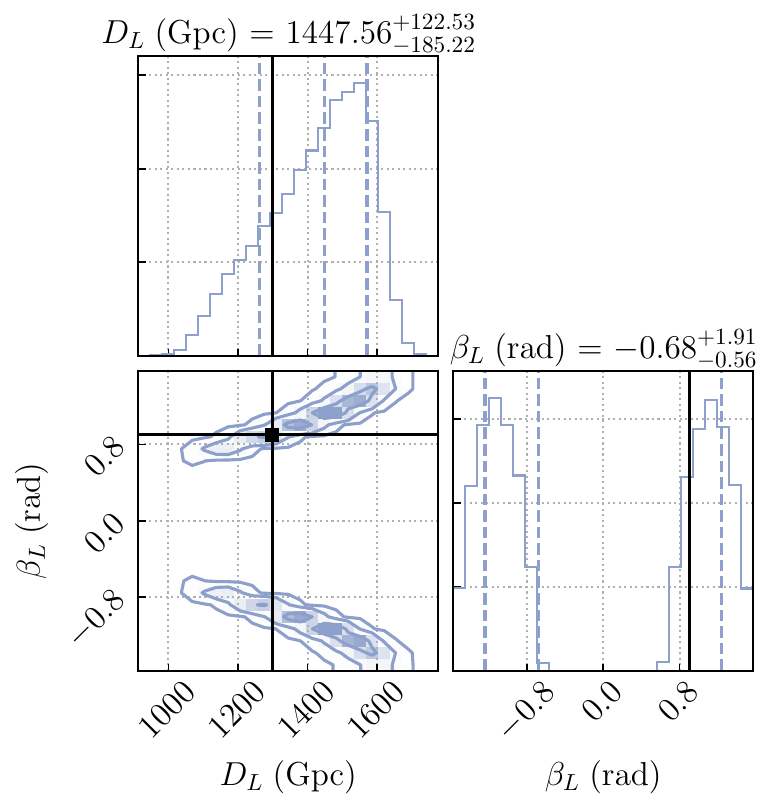}
\caption{The degeneracy between $D_L$ and $\beta_L$ causes a bias in the posterior of the luminosity distance at high redshifts.}
\label{fig:dL_bL_degeneracy}
\end{figure}

\section{Validation of Fisher matrix results}\label{app:fisher}
\noindent 
In Fig.~\ref{fig:fish_vs_PE}, we compare the errors on $D_L$ from the full Bayesian PE (histograms, with standard deviations marked by solid vertical lines) with those from a Fisher-matrix analysis (dashed vertical lines). The size of the statistical errors agrees well in all cases. For the highest-redshift runs, however, the PE posteriors have a median that is shifted from the injected value, whereas the Fisher estimates are unbiased by construction: the Fisher matrix approximates the likelihood as a Gaussian centered on the injected parameters. %
As a result, it captures the width of the posterior, but not the non-Gaussian features that arise from degeneracies among parameters, and which shift the marginalized $D_L$ distribution away from the injection. In our case, the shift is mainly caused by a degeneracy between $D_L$ and the ecliptic latitude in the LISA frame, $\beta_L$: increasing $|\beta_L|$ increases the SNR, which can be compensated by a larger distance. Figure~\ref{fig:dL_bL_degeneracy} shows the joint posterior on $D_L$ and $\beta_L$ for the $z=100$ run; the degeneracy is similar for the $z=50$ and the $z=20$, $M = 10^5\,M_\odot$ runs, whose $D_L$ posteriors are also shifted. At lower redshifts, the degeneracy is much less pronounced, and the posteriors are unbiased. The high-redshift runs also show multimodalities in the sky-location parameters, as discussed, e.g., in Ref.~\cite{Marsat:2020rtl}. Despite this shift, the injected values remain within $1\sigma$ of the posteriors, and, at these redshifts, the total error is in any case dominated by weak lensing (see Fig.~\ref{fig:PE}).

\section{Further results on the PBH interpretation}
\label{app:Rates}

\begin{figure}[t!]
\begin{center}
$$\includegraphics[width=.495\textwidth]{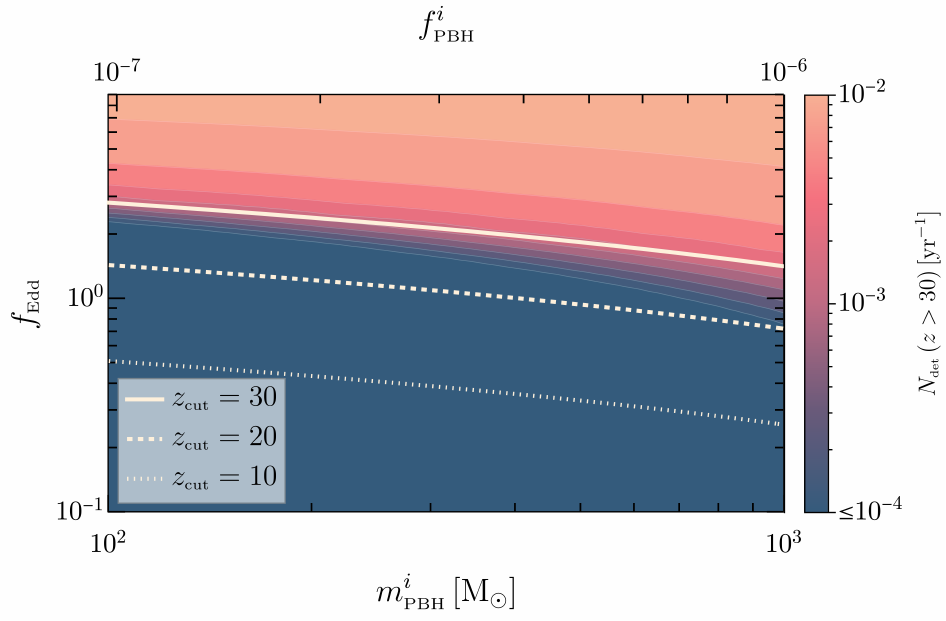}~~
\includegraphics[width=.495\textwidth]{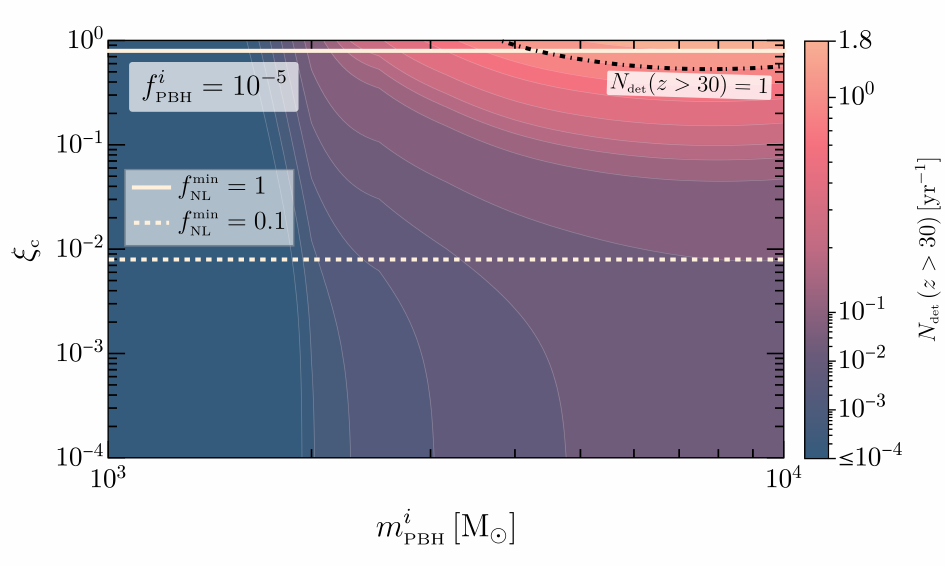}$$\vspace{-0.5cm}
\caption{\justifying
Detection prospects for very high-redshift mergers with $f_\PBH = 10^{-5}$. We show the number of detected events
at $z>30$ as a function of the initial PBH mass and of the Eddington fraction
$f_{\text{\tiny Edd}}$ (left) or the clustering amplitude $\xi_c$ (right). We
assume monochromatic PBH populations of equal-mass, non-spinning binaries and
count an event as detected if its SNR exceeds $20$ (see Fig.~\ref{fig:main}).}\label{fig:rate_f1e-5}  
\end{center}
\end{figure}

\noindent 
In this section, we assess the dependence of our results on the PBH abundance. Figure~\ref{fig:rate_f1e-5} shows the number of detected events at $z > 30$ for the accretion (left) and clustering (right) scenarios, as in the right panels of Fig.~\ref{fig:rate}, but assuming $f_\PBH = 10^{-5}$. In the accretion channel, this value should be understood as the final abundance reached at the end of the accretion process (i.e., at $z = z_{\text{\tiny{cut}}}$).
Reducing the abundance by a factor of $10$ decreases the merger rate in Eq.~\eqref{eq:rate} by a factor of $10^2$, as a consequence of the $f_\PBH^2$ scaling. This completely suppresses the accretion channel, for which the number of detected events above redshift $30$ drops well below unity. By contrast, the clustering scenario can still yield up to a few detectable events, provided that the clustering is increased to $\xi_c \simeq 1$, which corresponds to a larger local-type non-Gaussianity $f_{\text{\tiny{NL}}} \simeq 1$.

\end{document}